\documentclass[twoside,twocolumn,9pt]{article}
\usepackage{extsizes}
\usepackage[super,sort&compress,comma]{natbib} 
\usepackage[version=3]{mhchem}
\usepackage[left=1.5cm, right=1.5cm, top=1.785cm, bottom=2.0cm]{geometry}
\usepackage{balance}
\usepackage{mathptmx}
\usepackage{sectsty}
\usepackage{graphicx}
\usepackage{lastpage}
\usepackage[format=plain,justification=justified,singlelinecheck=false,font={stretch=1.125,small,sf},labelfont=bf,labelsep=space]{caption}
\usepackage{float}
\usepackage{fancyhdr}
\usepackage{fnpos}
\usepackage[english]{babel}
\addto{\captionsenglish}{%
  
}
\usepackage{array}
\usepackage{droidsans}
\usepackage{charter}
\usepackage[T1]{fontenc}
\usepackage[usenames,dvipsnames]{xcolor}
\usepackage{setspace}
\usepackage[compact]{titlesec}
\usepackage{hyperref}

\usepackage{amsmath,amssymb}

\usepackage{lineno}

\definecolor{cream}{RGB}{222,217,201}

\usepackage{placeins}
\begin{document}

\pagestyle{fancy}
\thispagestyle{plain}
\fancypagestyle{plain}{
\renewcommand{\headrulewidth}{0pt}
}

\makeFNbottom
\makeatletter
\renewcommand\LARGE{\@setfontsize\LARGE{15pt}{17}}
\renewcommand\Large{\@setfontsize\Large{12pt}{14}}
\renewcommand\large{\@setfontsize\large{10pt}{12}}
\renewcommand\footnotesize{\@setfontsize\footnotesize{7pt}{10}}
\makeatother
\newcommand{\red}[1]{\textcolor{red}{#1}}
\newcommand{\blue}[1]{\textcolor{blue}{#1}}
\newcommand{\green}[1]{\textcolor{Green}{#1}}

\renewcommand{\thefootnote}{\fnsymbol{footnote}}
\renewcommand\footnoterule{\vspace*{1pt}%
\color{cream}\hrule width 3.5in height 0.4pt \color{black}\vspace*{5pt}} 
\setcounter{secnumdepth}{5}

\makeatletter 
\renewcommand\@biblabel[1]{#1}
\renewcommand\@makefntext[1]%
{\noindent\makebox[0pt][r]{\@thefnmark\,}#1}
\makeatother 
\renewcommand{\figurename}{\small{Fig.}~}
\sectionfont{\sffamily\Large}
\subsectionfont{\normalsize}
\subsubsectionfont{\bf}
\setstretch{1.125} 
\setlength{\skip\footins}{0.8cm}
\setlength{\footnotesep}{0.25cm}
\setlength{\jot}{10pt}
\titlespacing*{\section}{0pt}{4pt}{4pt}
\titlespacing*{\subsection}{0pt}{15pt}{1pt}

\fancyfoot{}
\fancyfoot[LO,RE]{\vspace{-7.1pt}\includegraphics[height=9pt]{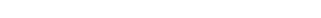}}
\fancyfoot[RO]{\footnotesize{\sffamily{1--\pageref{LastPage} ~\textbar  \hspace{2pt}\thepage}}}
\fancyfoot[LE]{\footnotesize{\sffamily{\thepage~\textbar\hspace{3.45cm} 1--\pageref{LastPage}}}}
\fancyhead{}
\renewcommand{\headrulewidth}{0pt} 
\renewcommand{\footrulewidth}{0pt}
\setlength{\arrayrulewidth}{1pt}
\setlength{\columnsep}{6.5mm}
\setlength\bibsep{1pt}

\makeatletter 
\newlength{\figrulesep} 
\setlength{\figrulesep}{0.5\textfloatsep} 

\newcommand{\topfigrule}{\vspace*{-1pt}%
\noindent{\color{cream}\rule[-\figrulesep]{\columnwidth}{1.5pt}} }

\newcommand{\botfigrule}{\vspace*{-2pt}%
\noindent{\color{cream}\rule[\figrulesep]{\columnwidth}{1.5pt}} }

\newcommand{\dblfigrule}{\vspace*{-1pt}%
\noindent{\color{cream}\rule[-\figrulesep]{\textwidth}{1.5pt}} }

\makeatother

\twocolumn[
  \begin{@twocolumnfalse}
\vspace{1em}
\sffamily
\begin{tabular}{m{0.0cm} p{18.0cm} }

 & \noindent\LARGE{\textbf{From Fracture to Flow: Crossover Dynamics of Interfacial Carbon Black Films in Sumi-wari}} \\
\vspace{0.3cm} & \vspace{0.3cm} \\

 & \noindent\large{Michiko Shimokawa,$^{\ast}$\textit{$^{a}$}, Akie Kinoshita,\textit{$^{a}$}, Lucas Goehring,\textit{$^{b}$}, Ludovic Pauchard,\textit{$^{c}$}
 and Hidetsugu Sakaguchi\textit{$^{d}$}} \\

 \vspace{0.3cm} & \vspace{0.3cm} \\

 & \noindent\normalsize{
Viscoelastic fracture in thin films is a fundamental topic in soft matter physics. 
However, systematic studies of the continuous crossover from elasticity-dominated fracture to viscosity-dominated flow remain limited.
Here, we investigate this crossover using \textit{sumi-wari},
a phenomenon in which a film, composed of carbon black particles and a polymeric binder, 
floating on a liquid surface fractures due to a surfactant-induced surface tension gradient.
Previous studies have shown that increasing the glycerol concentration in the subphase or decreasing the setting time for film solidification leads to an increase in the number of crack spikes. 
We demonstrate that a further increase in glycerol concentration or a further reduction in setting time completely suppresses spike formation, resulting in a morphological crossover from star-shaped to smooth circular patterns.
Analysis of the crack-tip profiles reveals that deviations from the scaling predicted by classical linear elastic fracture mechanics increase as the glycerol concentration increases or the setting time decreases.
Furthermore, at high glycerol concentrations or short setting times, the temporal evolution of the pattern radius $R$ is consistent with the power-law scaling $R \sim t^{1/3}$, 
which is also observed in \textit{sumi-nagashi}, 
where sumi colloids are transported along the liquid surface.
These findings suggest that sumi-wari exhibits a crossover from elastic fracture to liquid film flow, governed by the glycerol concentration and setting time.
} \\

\end{tabular}

 \end{@twocolumnfalse} \vspace{0.6cm}

  ]

\renewcommand*\rmdefault{bch}\normalfont\upshape
\rmfamily
\section*{}
\vspace{-1cm}


\footnotetext{\textit{$^{a}$~Nara Women's University, Kita-uoya Nishimachi, Nara, 630-8560, Japan. E-mail: shimokawa@cc.nara-wu.ac.jp}}
\footnotetext{\textit{$^{b}$~School of Science and Technology, Nottingham Trent University, Clifton Lane,
Nottingham, NG11 8NS, UK.}}
\footnotetext{\textit{$^{c}$~Fluides, Automatique et Syst\`emes Thermiques, Rue Andr\'e Rivi\`ere, 91405 Orsay cedex, France.}}
\footnotetext{\textit{$^{d}$~Nihon University, 3-11-3 Kanda-Surugadai, Chiyoda-ku, Tokyo, 101-8308, Japan.}}





\newcommand{\bx}{{\bf x}}
\newcommand{\be}{{\bf e}}

\section{Introduction}
Viscoelastic fracture phenomena exhibit a wide variety of crack patterns arising from the interplay between elastic energy storage and viscous stress relaxation within materials\cite{Bacchin2018, pattern3, balloon, magma1}. 
In particular, fracture in thin-film geometries is not only a fundamental topic in soft matter physics but also has important implications for industrial processes, 
including coating formation\cite{coating}, interfacial debonding in adhesive systems\cite{adhesion}, and flexible device fabrication\cite{device}.
Previous studies on thin-film fracture have often focused on distinct limiting regimes, 
including brittle fracture in elastic solids\cite{elastic}, ductile fracture involving plastic deformation\cite{colloid, Bacchin2018}, and viscous fingering in fluid systems\cite{fingering}. 
However, how fracture mechanisms and crack patterns evolve across material responses, from elasticity-dominated to viscosity-dominated behavior, remains an important question, particularly when investigated systematically within a single experimental setup under controlled conditions.

\begin{figure}[tbp]
\centering
  \includegraphics[width = \linewidth]{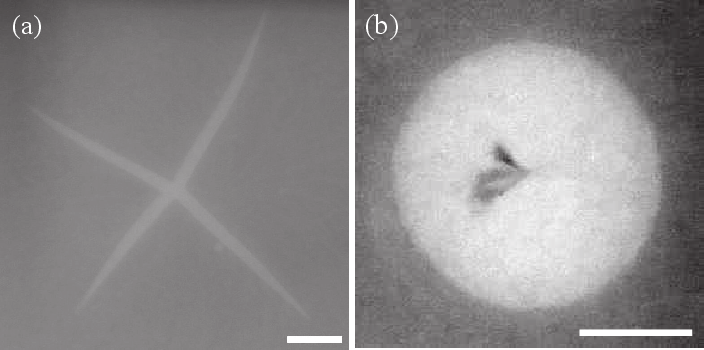}
  \caption{
(a) Sumi-wari and (b) sumi-nagashi patterns observed at a glycerol concentration of $c=0\%$ and a setting time of $T=15$ min. 
The subphase contained $6.8 \times 10^{-2}$ g of alum (approximately $4.6 \times 10^{-1}$ g/L) in (a) and no alum in (b).
Scale bars represent 20 mm.
}
  \label{fgr:art}
\end{figure}

In this study, we address this question through experiments on the sumi-wari phenomenon, a traditional Japanese craft technique\cite{nakaya,terada1,terada2}.
This experiment allows us to observe 
thin-film
fracture phenomena over a broad range of material responses, from elasticity-dominated to viscosity-dominated behavior under identical experimental conditions. 
Sumi-wari involves the fracture of a thin film of sumi\cite{sumi1,sumi2} (traditional Japanese black ink) floating on a liquid surface. 
When a surfactant-coated toothpick is inserted into the sumi film, the surface tension difference generates stresses within the film, leading to the spontaneous formation of a star-shaped crack pattern.
In our previous study, we reported that increasing the glycerol concentration in the liquid subphase beneath the sumi film increases the number of spikes in the sumi-wari pattern, 
accompanied by a decrease in the film's stiffness~\cite{sumiwari1}.
In the present study, we demonstrate that further increasing the glycerol concentration completely suppresses spike formation, leading to a morphological crossover from a star-shaped crack pattern to a smooth, circular pattern.
Notably, this crossover cannot be explained solely within the framework of elastic fracture mechanics.
By comparing the sumi-wari pattern shown in Fig.~\ref{fgr:art}(a) with the sumi-nagashi pattern shown in Fig.~\ref{fgr:art}(b)
—which arises from the transport of sumi colloids across a liquid surface~\cite{suminagashi}—
and analysing the crack-tip geometry in detail, we provide a physical interpretation of the mechanisms underlying the morphological crossover and the associated fracture behavior.

\FloatBarrier
\section{Experimental methods}
\begin{figure}[t]
\centering
  \includegraphics[width = 0.8\linewidth]{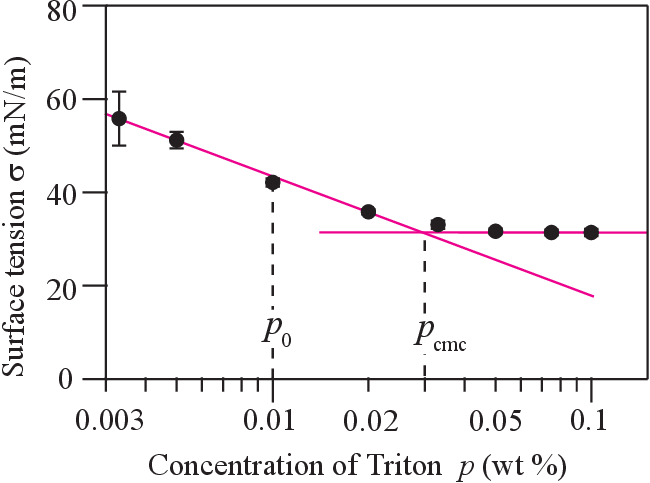}
  \caption{Relationship between
surface tension $\sigma$ and
weight concentration $p$ of Triton in the solution. 
The critical micelle concentration (CMC), denoted by
$p_{\mathrm{cmc}}$, is approximately 0.03 wt\%.
The initial Triton concentration $p_0$ is 0.01 wt\%.}
  \label{fgr:surface}
\end{figure}

We used a glycerol solution, an alum solution, sumi ink, and a Triton solution.
The glycerol solution was prepared by mixing glycerol (Glycerol, Fujifilm) with tap water. 
We controlled the glycerol concentration $c$ in our experiments, where $c$ is the weight percentage of glycerol in the water–glycerol solution.
The alum solution was prepared by  
dissolving calcined
alum ($\rm{Al~NH_4 (SO_4)_2}$, Yaki Myoban, Tsukemoto) in deionized water. 
The molar concentration of the alum solution was $2.1 \times 10^{-2}$ M.
The sumi ink (Bokuju BO1020, KAIMEI), also known as Chinese ink, is 
composed of carbon black particles, an animal-based glue as a binder (typically collagen), and water~\cite{sumi1,sumi2}. 
A 0.01 $\mathrm{wt}\%$ Triton solution was prepared by mixing Triton (Triton X-100, Sigma-Aldrich) with deionized water.
The surface tension $\sigma$ is $42.1\pm0.9$ mN/m, which was measured by a surface tension meter (Kyowa Kaimen Kagaku, DMs401).
Figure~\ref{fgr:surface} shows the dependence of the surface tension, $\sigma$, on the Triton concentration, $p$, where $p$ is expressed in weight percent (wt$\%$).
The measured surface tension decreases with increasing $p$ at low concentrations and approaches a plateau at higher concentrations.
The trend is consistent with that reported in a previous paper\cite{surface}.
The initial Triton concentration was set to 
$p=p_0=0.01$ wt$\%$
 in our experiments,
which is well below the critical micelle concentration (CMC) $p_{\mathrm{cmc}}$ of approximately 0.03 wt$\%$, as demonstrated in Fig.~\ref{fgr:surface}. 
As the pattern expands, surfactant is expected to redistribute over the increasing interfacial area. 
This redistribution may reduce the local surfactant concentration at the interface and weaken the surface-tension gradient that drives the expansion. 
The interfacial surfactant distribution was not measured directly. 

\begin{figure}[tbp]
\centering
  \includegraphics[width = \linewidth]{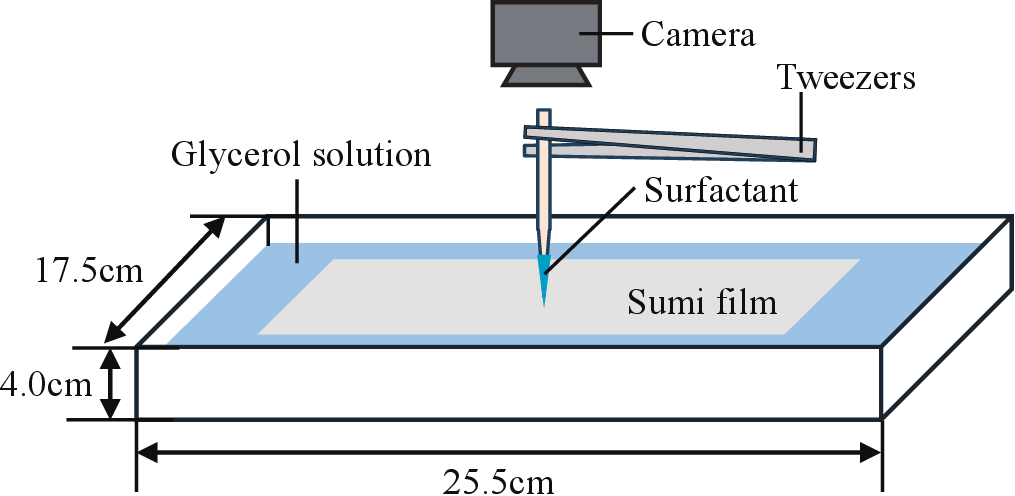}
  \caption{Schematic of the experimental setup.}
  \label{fgr:setup}
\end{figure}

The experimental setup is sketched in Fig.~\ref{fgr:setup}.
The dimensions of the experimental container were 17.5 cm in length, 25.5 cm in width, and 4.0 cm in height.
The thickness of the solution was approximately 3 mm. 
First, we poured 150 mL of alum-glycerol solution.
The solution in the tray contained $6.8 \times 10^{-2}$ g of alum.
The concentration of the alum was approximately $4.6 \times 10^{-1}$ g/L.
Next, a brush coated with sumi ink was gently brought into contact with the solution surface.
Then, the ink spread rapidly across the surface.
The system was then left for $T\ \text{minutes}$, during which time a rigid sumi film formed through the aggregation of soot particles (i.e., colloidal carbon). 
In addition to $c$, we also controlled the setting time $T$ in the experiments.
The sumi film floated stably on the solution throughout the experiments.
Finally, the tip of a toothpick with a diameter of 1.8 mm, coated with the 
Triton solution, was inserted into the sumi film. 
This caused the spontaneous formation of sumi-wari cracks. 
The time evolution of the sumi-wari patterns was recorded using a camera (HC-X1500, Panasonic) positioned above the container. 
Crack shapes were analyzed using snapshots extracted from the recorded videos. 
In particular, narrow cracks observed at low $c$ or long $T$ were imaged using a camera (EOS Kiss X6i, Canon) 
with a macro lens (25 mm F2.8 ULTRA MACRO 2.5–5X, LAOWA) to obtain high-resolution images. 
The captured images were analyzed using Fiji to investigate crack propagation and crack-tip shapes \cite{Fiji}.

\FloatBarrier
\section{Experimental results}
\subsection{Dependence on glycerol concentration, $c$, in the subphase}

\begin{figure}[tbp]
\centering
  \includegraphics[width = 0.5\textwidth]{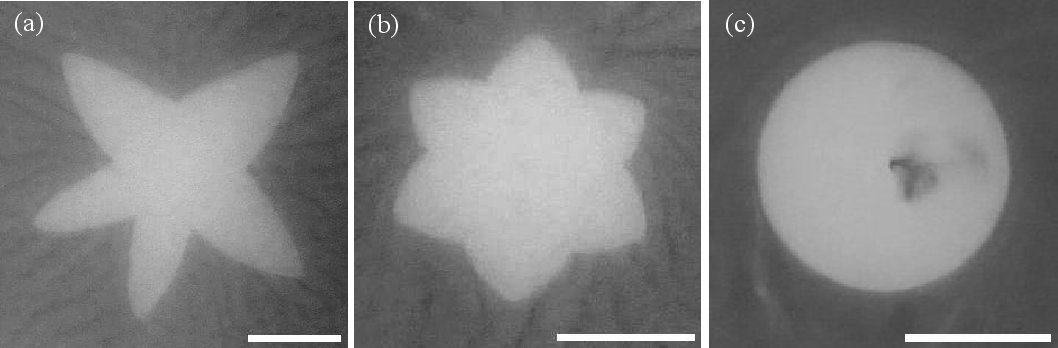}
  \caption{(a)-(c) Sumi-wari patterns in experiments with (a) glycerol concentration $40~\%$, (b) $65~\%$, and (c) $90~\%$, respectively.
The setting time $T$ was kept at 15 min in these experiments.
The scale bars represent 20 mm.}
  \label{fgr:sumi-wari}
\end{figure}

In our previous paper
\cite{sumiwari1}, 
we reported that the sumi-wari patterns depend on the glycerol concentration $c$ in the range of $0\% \le c \le 35\%$, 
where $c$ is the weight percentage of glycerol in the water-glycerol solution. 
In the present study, we investigated the pattern formation of sumi-wari over a wider range of $0\% \le c \le 90\%$. 
To facilitate comparison with the previous work, we maintained the setting time at $T = 15\text{ min}$.

Figure~\ref{fgr:art}(a) and Figs.~\ref{fgr:sumi-wari}(a)–(c) show the sumi-wari patterns obtained at glycerol concentrations of $c = 0\%$, $40\%$, $65\%$, and $90\%$, respectively, 
with the setting time fixed at $T = 15$ min.
The images were taken after the patterns had stopped evolving.
The spike length decreased as $c$ increased, and the spikes disappeared at sufficiently high $c$.
The morphological crossover from star-shaped patterns to circular patterns, illustrated in Figs.~\ref{fgr:sumi-wari}(a)–(c), is a new finding of the present study.

\begin{figure}[h]
\centering
  \includegraphics[width=0.4\textwidth]{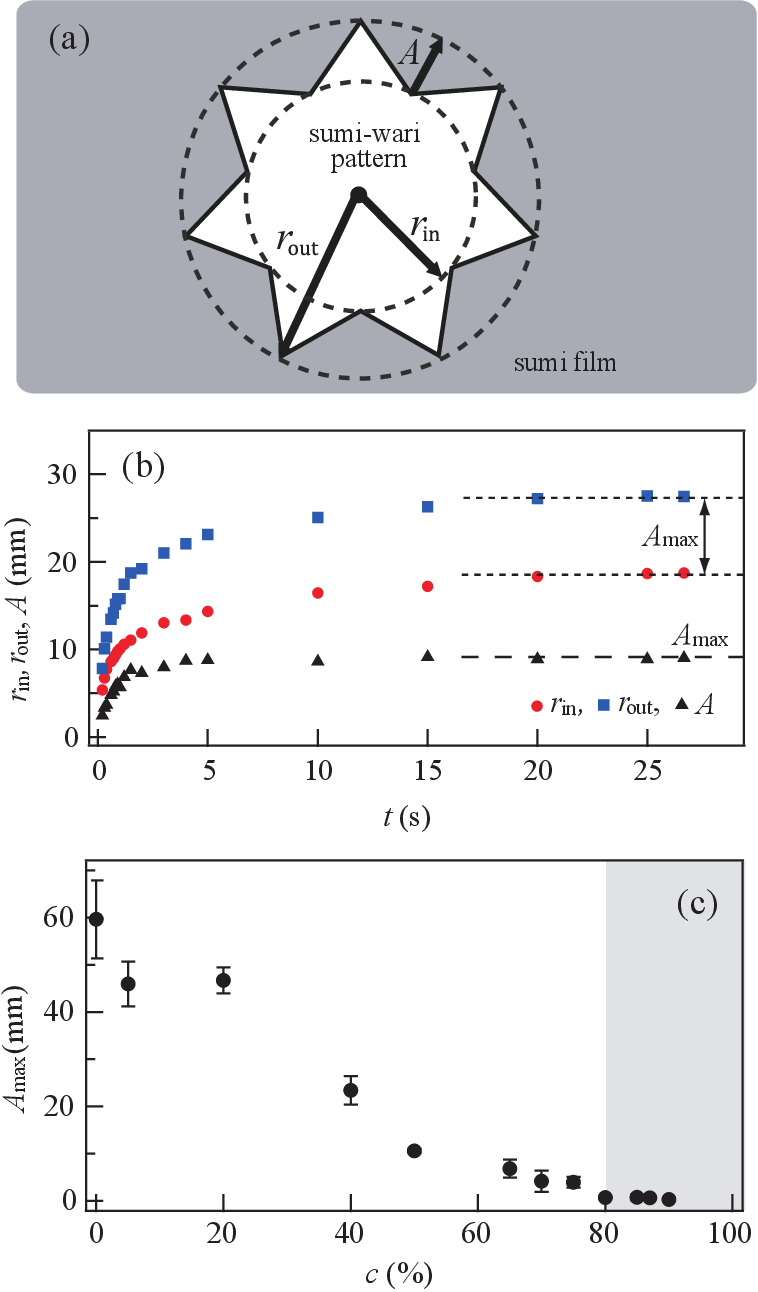}
  \caption{(a) Schematic of the amplitude $A=r_\mathrm{out}-r_\mathrm{in}$,
where $r_\mathrm{in}$ and $r_\mathrm{out}$ are the radii of the inner and outer circles of the sumi-wari pattern, respectively.
(b) Time series of $r_\mathrm{in}$, $r_\mathrm{out}$ and $A$, where $t=0$ is a time when the toothpick is inserted in the sumi film.
Filled circles, filled squares and filled triangles represent data for  $r_\mathrm{in}$, $r_\mathrm{out}$ and $A$ in experiments with $c=65~\%$.
(c) Relationship between the maximum crack length $A_\mathrm{max}$ of the sumi-wari pattern 
and the glycerol concentration $c$ in the subphase solution, 
where $A_\mathrm{max}$ denotes the saturation value of $A$.
The gray region indicates the range in which smooth circular patterns appear.}
  \label{fgr:2A}
\end{figure}

We investigated the time evolution of the radii of the inner and outer circles 
that delimit the sumi-wari pattern, 
$r_\mathrm{in}$ and $r_\mathrm{out}$, respectively, and their difference, $A = r_\mathrm{out} - r_\mathrm{in}$, as illustrated in Fig.~\ref{fgr:2A}(a).
As shown in Fig.~\ref{fgr:2A}(b), $r_\mathrm{in}$, $r_\mathrm{out}$, and $A$ increase with time and eventually reach steady values. 
Here, $t=0$ corresponds to the moment when the surfactant-coated toothpick was inserted in the sumi film.
To quantify the morphological crossover of the sumi-wari pattern, we investigated the saturated amplitude $A_\mathrm{max}$ of the final pattern. 
This quantity serves as a measure of the characteristic spike length: $A_\mathrm{max} \neq 0$ indicates a star-shaped pattern with spikes, whereas $A_\mathrm{max} \approx 0$ corresponds to an approximately circular pattern.
Figure~\ref{fgr:2A}(c) shows the dependence of $A_\mathrm{max}$ on $c$.
The characteristic spike length approaches zero near $c\sim80~\%$, suggesting a morphological crossover in this concentration range for $T=15$ min.

\begin{figure*}[tbp]
\centering
  \includegraphics[width = \linewidth]{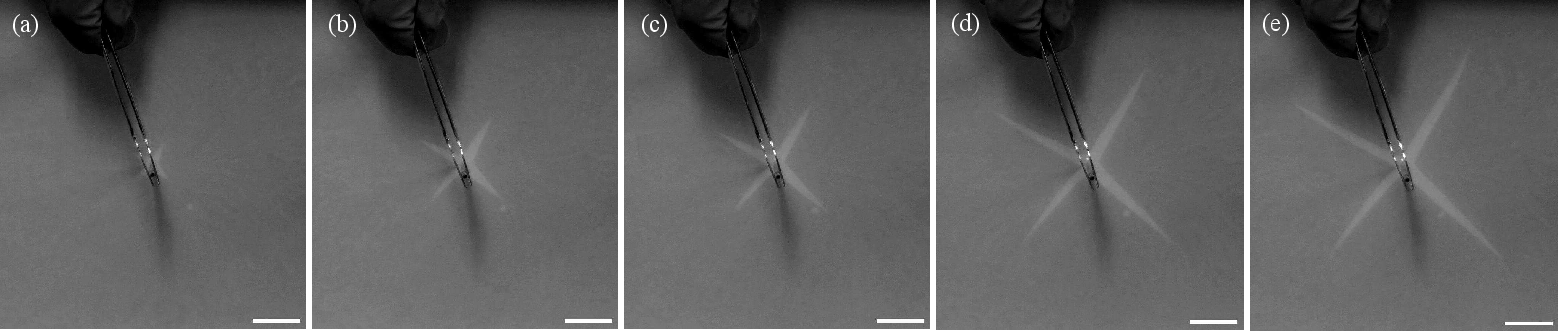}
  \caption{Time series of a sumi-wari pattern 
in an experiment with no added glycerol ($c=0~\%$).
Images were captured at (a) $t=0.1$ s, (b) 0.5 s, (c) 1.0 s, (d) 5.0 s and (e) 10.0 s, where $t=0$ corresponds to the moment the surfactant-coated toothpick was inserted.
The scale bars represent 20 mm.}
  \label{fgr:time-sumiwari}
\end{figure*}

We captured the temporal evolution of the sumi-wari patterns 
observed in the case with no added glycerol ($c=0~\%$).
Figures~\ref{fgr:time-sumiwari}(a)-(e) are photos of sumi-wari patterns at (a) $t = 0.1$ s, (b) 0.5 s, (c) 1.0 s, (d) 5.0 s, and (e) 10.0 s.
The spikes appeared as soon as we inserted the toothpick into the sumi film.
The number of spikes remained constant at four, while their length increased over time.
This behavior of sumi-wari was also reported in our previous paper\cite{sumiwari1}.

\begin{figure}[t]
\centering
  \includegraphics[width=0.35\textwidth]{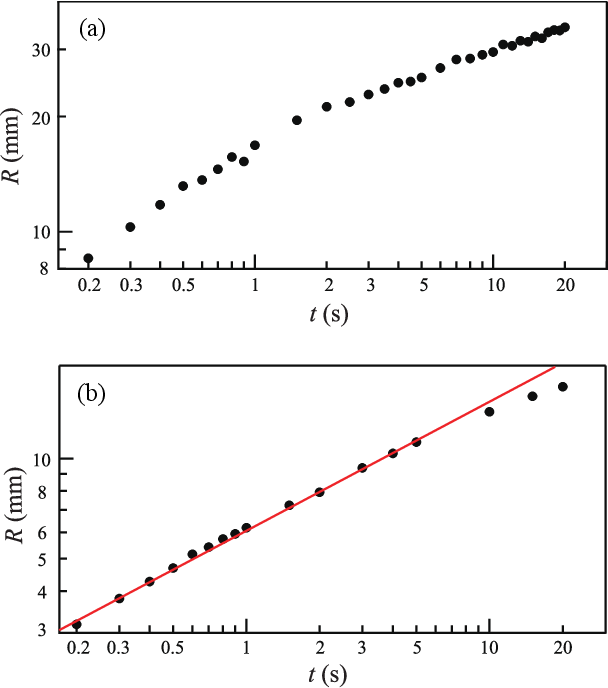}
  \caption{Relationship between the characteristic pattern length $R$
and time $t$. 
The time $t = 0$ corresponds to the moment the surfactant-coated toothpick was inserted, and $R = (r_\mathrm{in} + r_\mathrm{out})/2$, as shown in Fig.~\ref{fgr:2A}(a).
The glycerol concentrations for the experimental conditions in the figure are (a) $c=0~\%$ and (b) $90~\%$, respectively.
The solid line in (b) represents a power-law fit with an exponent of 1/3.}
  \label{fgr:power-sumiwari}
\end{figure}

We investigated the characteristic length $R$, defined as $R=(r_\mathrm{in}+r_\mathrm{out})/2$.
Figures~\ref{fgr:power-sumiwari}(a) and (b) show the time evolution of $R$ for (a) $c=0\%$ and (b) $c=90\%$, respectively.
The temporal behavior of $R$ changes across the crossover concentration $c_\mathrm{cross}\sim80\%$, as shown in Fig.~\ref{fgr:2A}(c).
For $c\lesssim c_\mathrm{cross}$, the time evolution of $R$ does not follow a power law, whereas for $c\gtrsim c_\mathrm{cross}$, it exhibits power-law behavior.
In the circular-pattern regime ($c\gtrsim c_\mathrm{cross}$), the measured radius is approximately consistent with a power-law exponent of $1/3$ over the fitted time interval.

\begin{figure}[t]
\centering
  \includegraphics[width=0.35\textwidth]{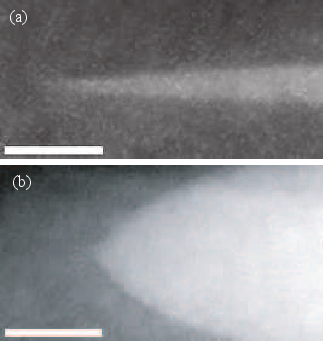}
  \caption{Crack tip photos captured in sumi-wari experiments with the glycerol concentrations (a) $c=0~\%$ and (b) $40~\%$, respectively. 
The spatial resolution of these images is 0.16 mm/pixel.
The scale bars represent 10 mm.}
  \label{fgr:tip}
\end{figure}

To quantify how $c$ affects crack-tip morphology, we analysed the final spike shapes of the patterns using snapshots extracted from the recorded videos.
Images in Fig.~\ref{fgr:tip} were captured in experiments with the subphase solution with (a) $c=0~\%$ and (b) $40~\%$, respectively.
The spike width increases with $c$.

\begin{figure}[tbp]
\centering
  \includegraphics[width=0.35\textwidth]{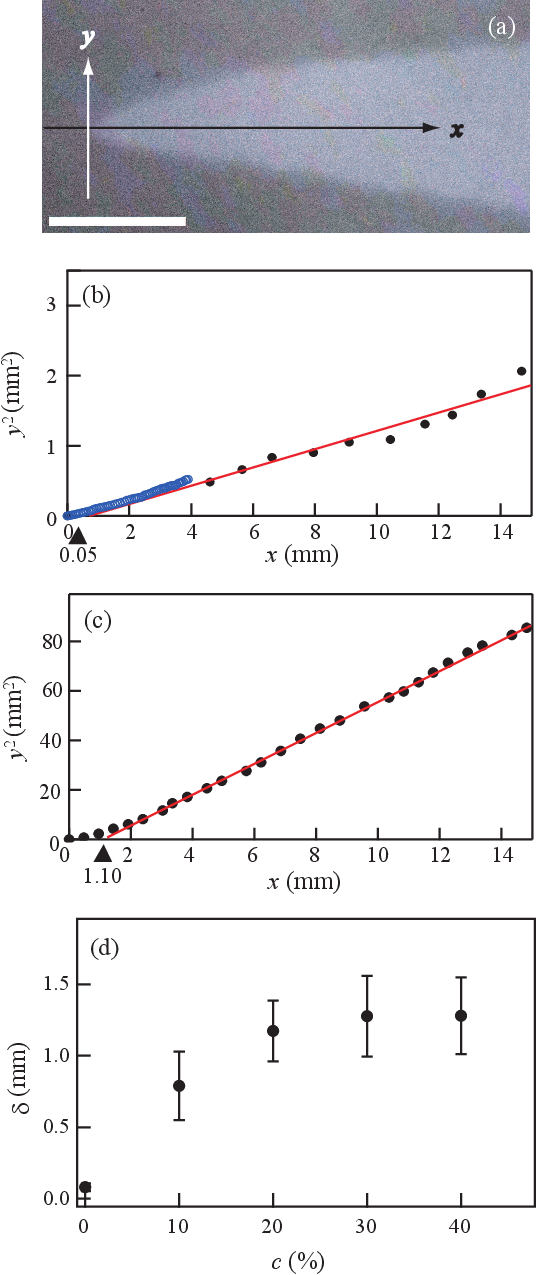}
  \caption{(a) Schematic drawing of the coordinate system defined for quantifying the crack shape,
where $x$ and $y$ represent the central and vertical axes of the crack shape, respectively.
The background photograph shows the crack tip captured in the experiment at $c=0\%$, and the scale is one-tenth that of Fig.~\ref{fgr:tip}(a). 
The spatial resolution of these images is 0.002 mm/pixel.
The scale bar represents 1.0 mm.
(b, c) Relationship between $x$ and $y^2$ obtained from experiments with (b) $c=0~\%$ and (c) $40~\%$.
Open circles in (b) represent data extracted from the high-resolution images in (a), whereas the filled circles represent data derived from the images in Figs.~\ref{fgr:tip}(a) and (b).
(d) Relationship between $c$ and $\delta$.}
  \label{fgr:plastic}

\end{figure}
We defined the $x$- and $y$-axes as shown in Fig.~\ref{fgr:plastic}(a), with the origin $(x,y)=(0,0)$ at the crack tip and the $x$-axis along the symmetry axis of the crack profile. 
We then quantitatively analyzed the crack shape.
As shown in Figs.~\ref{fgr:art}(a) and \ref{fgr:tip}(a), the cracks at low $c$ were too narrow to be accurately resolved 
at an image resolution of 0.16 mm/pixel. 
To obtain higher-resolution images, we additionally used a digital single-lens reflex (DSLR) camera (EOS Kiss X6i, Canon)
equipped with a macro lens 
(25 mm F2.8 ULTRA MACRO 2.5--5X, LAOWA) to capture the crack pattern at $c=0\%$
with a resolution of 0.002 mm/pixel. 
Note that the scale bar in Fig.~\ref{fgr:plastic}(a) is one-tenth as long as those in Figs.~\ref{fgr:tip}(a) and (b).

Figures~\ref{fgr:plastic}(b) and (c) show the relationship between $x$ and $y^2$ obtained from experiments at $c=0~\%$ and $40~\%$, respectively.
The data for $c=0\%$ were obtained from the images in Figs.~\ref{fgr:tip}(a) and \ref{fgr:plastic}(a), 
whereas those for $c=40\%$ were obtained from the image in Fig.~\ref{fgr:tip}(b). 
In Fig.~\ref{fgr:plastic}(b), the open circles ($0\lesssim x\lesssim 4.7$) represent the data obtained from the high-resolution image in Fig.~\ref{fgr:plastic}(a), 
whereas the filled circles ($0\lesssim x\lesssim 15$) represent the data obtained from the image in Fig.~\ref{fgr:tip}(a).

The data of Figs.~\ref{fgr:plastic}(b) and (c) were in good agreement with $y^2\propto~x-\delta$, 
where $\delta>0$ denotes the $x$-coordinate of the extrapolated intersection with $y^2=0$. 
For $c > 40\%$, the fitting range was too limited to reliably estimate $\delta$.
The value of $\delta$ increases with glycerol concentration, as shown in Fig.~\ref{fgr:plastic}(d). 
In the limit $\delta\approx 0$, the profile approaches the classical parabolic scaling $y\propto\sqrt{x}$, consistent with linear elastic fracture mechanics. 
A nonzero $\delta$ quantifies the deviation from this reference profile, 
but does not uniquely identify its physical origin.

\subsection{Dependence of the pattern on the setting time, $T$.}

\begin{figure}[tbp]
\centering
  \includegraphics[width = \linewidth]{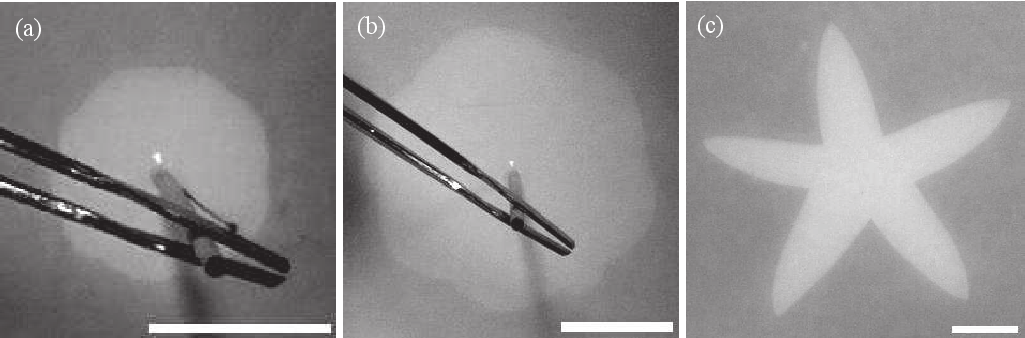}
  \caption{(a)-(c) Sumi-wari patterns in experiments with (a) setting time $T=10$ s, (b) 40 s, and (c) 3 min, respectively.
These patterns are observed in experiments with $c=0~\%$. 
The scale bars represent 20 mm.}
  \label{fgr:aging_sumiwari}
\end{figure}

We investigated how the sumi-wari patterns changed with the film age $T$, 
defined as the time interval between spreading the sumi ink across the subphase interface and inserting a surfactant-coated toothpick into the film.
By varying $T$ in experiments with $c=0\%$, we observed systematic changes in the sumi-wari patterns, as shown in Fig.~\ref{fgr:aging_sumiwari}. 
Similar results have been reported in previous studies\cite{terada1, terada2}. 
The changes in the patterns with increasing $T$ exhibit a similar trend to those observed with decreasing $c$, as shown in Fig.~\ref{fgr:sumi-wari}.

\begin{figure}[tbp]
\centering
  \includegraphics[width=0.35\textwidth]{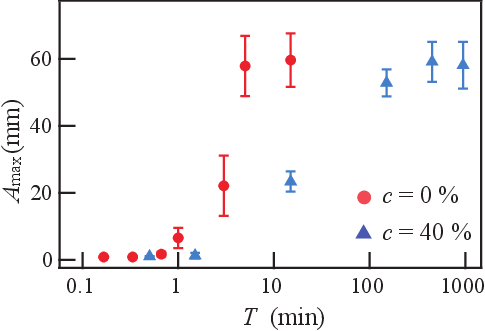}
  \caption{Relationship between the maximum crack length $A_\mathrm{max}$ of the sumi-wari pattern
and the setting time $T$. 
The filled circles and filled triangles represent the data obtained from experiments with $c=0~\%$ and $40~\%$, respectively.}
  \label{fgr:aging_A}
\end{figure}

Figure~\ref{fgr:aging_A} shows the relationship between 
the setting time $T$ and the characteristic spike length $A_\mathrm{max}$. 
The filled circles and filled triangles represent data obtained from experiments with $c = 0\%$ and $40\%$, respectively. 
These results indicate that a circular pattern without spikes ($A_\mathrm{max}\sim0$) appears for $T \lesssim~T_\mathrm{cross}$, 
whereas a star-shaped pattern with spikes ($A_\mathrm{max}\neq0$) appears for $T \gtrsim~T_\mathrm{cross}$.
Here, $T_\mathrm{cross} \sim 0.7$ min for $c = 0\%$ and $T_\mathrm{cross} \sim 1.5$ min for $c = 40\%$, 
and the value $T_\mathrm{cross}$ shifts with $c$.

\begin{figure}[tbp]
\centering
  \includegraphics[width=0.35\textwidth]{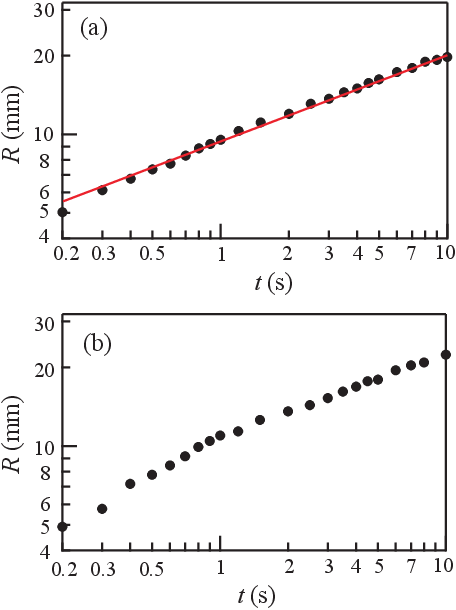}
  \caption{Relationship between the characteristic pattern length $R$ for sumi-wari experiments with $c=40\%$
and time $t$. 
The time $t = 0$ corresponds to the moment the surfactant-coated toothpick was inserted, and $R = (r_\mathrm{in} + r_\mathrm{out})/2$, as shown in Fig.~\ref{fgr:2A}(a).
The setting times for the experimental conditions in the figure are (a) $T=0.5$ min and (b) 950 min, respectively.
The solid line in (a) represents the power-law function with an exponent of 1/3.}
  \label{fgr:power_aging}
\end{figure}

We investigated the $T$ dependence of the relationship between 
time $t$ and the characteristic length of the pattern $R=(r_\mathrm{in} + r_\mathrm{out})/2$ in experiments with $c = 40\%$. 
In the case of the circular pattern formation for low $T$, the relationship obtained from our experiments is close to the scaling $R \sim t^{1/3}$ represented by the solid line in Fig.~\ref{fgr:power_aging}(a).
In contrast, in the case of the star-shaped pattern formation with spikes for sufficiently large $T$, $R$ does not follow the $t^{1/3}$ scaling. 
This indicates that the relationship between $R$ and $t$ depends on the morphology of the sumi-wari pattern, namely, 
whether the pattern is circular and lacks spikes or exhibits spikes. 
This tendency is similar to that observed in experiments with several $c$, as shown in Fig.~\ref{fgr:power-sumiwari}.

\begin{figure}[h]
\centering
  \includegraphics[width=0.35\textwidth]{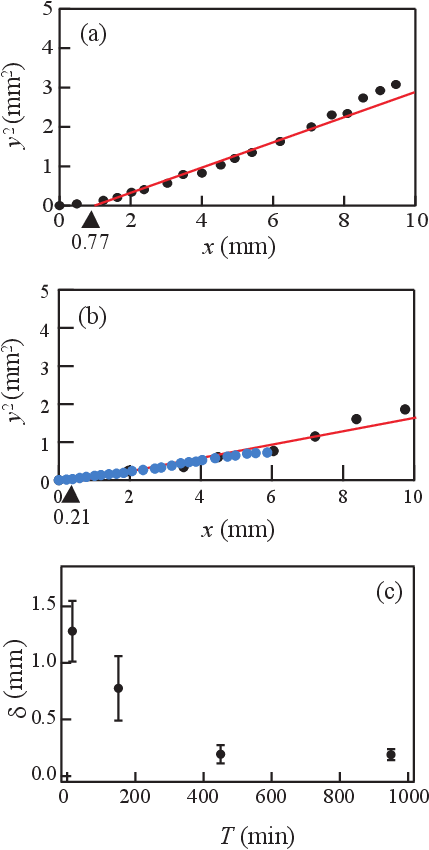}
  \caption{(a, b) Relationship between $x$ and $y^2$ obtained from experiments with setting times of (a) $T=150$ min and (b) $950$ min for sumi-wari experiments with $c=40\%$, 
where $x$ and $y$ represent the central and vertical axes of the crack shape, respectively.
The open circles represent data extracted from the high-resolution image such as that in Fig.~\ref{fgr:plastic}(a), whereas the filled circles represent data extracted from the standard-resolution images such as those in Figs.~\ref{fgr:tip}(a) and (b).
(c) Relationship between $\delta$
and $T$.}
  \label{fgr:cracktip_aging}
\end{figure}

We also investigated the shape of the crack tip for several $T$ in experiments with $c=40\%$.
Figures~\ref{fgr:cracktip_aging}(a) and (b) show the data obtained from experiments with $T=150$ min and $950$ min, respectively.
Using the same method as in Fig.~\ref{fgr:plastic}, 
we fitted the data linearly to estimate $\delta$, defined as the $x$-coordinate of the intersection with $y^2 = 0$.
Figure~\ref{fgr:cracktip_aging}(c) shows the setting-time dependence of the mean $\delta$, calculated from three independent experiments under each condition.

\FloatBarrier
\section{Discussion}
The experiments reveal three changes as $c$ increases or $T$ decreases: 
the suppression of radial spikes, an increased deviation of crack-tip profiles from the reference parabolic shape, 
and the emergence of radial growth approximately following $R\sim t^{1/3}$ in circular patterns. 
In the following, we discuss these observations in terms of the relative contributions of fracture and flow to the interfacial dynamics.

First, we discuss the dynamics of the circular patterns observed at high $c$ or low $T$. 
In the circular-pattern regime, the radius $R$ increases approximately as $t^{1/3}$ (Figs.~\ref{fgr:power-sumiwari}(b) and \ref{fgr:power_aging}(a)). 
A similar trend is observed in sumi-nagashi, where sumi colloidal particles do not form an aggregated film but are transported along the subphase surface by interfacial-tension gradients (Appendix A). 
This similarity suggests that the expansion of circular patterns in sumi-wari may also involve the transport of sumi colloidal particles by Marangoni flow driven by interfacial-tension gradients.

A simple scaling argument can account for this exponent. If a fixed total amount $M$ of surfactant is distributed over an interfacial region of radius $R$, 
the characteristic surface concentration $\Gamma$ scales as $\Gamma\sim M/R^2$.
The initial concentration of Triton was $p \sim 0.01$ wt$\%$ (Fig.~\ref{fgr:surface}),
which is below the critical micelle concentration $p_{\mathrm{cmc}}\sim0.03$ wt\%. 
As the pattern expands, the surfactant is assumed to redistribute over the increasing interfacial area, 
leading to a decrease in the characteristic surface concentration $\Gamma$.
Assuming that the surfactant concentration outside the spreading region is sufficiently low and that the surface equation of state
is locally linear, 
the characteristic surface-tension difference $\Delta\sigma$ scales as 
$\Delta\sigma\sim \alpha\Gamma$, where $\alpha$ is the magnitude of the local slope of the surface equation of state.
The resulting Marangoni stress is of order $\Delta\sigma/R\sim \alpha M/R^3$. 
Assuming a characteristic flow velocity $U$ and a viscous velocity gradient of order $U/R$, the balance between Marangoni and viscous stresses gives $\eta U/R\sim \alpha M/R^3$, 
where $\eta$ is the dynamic viscosity of the subphase.
Taking $U\sim \mathrm{d}R/\mathrm{d}t$ yields $R^3(t)-R^3(0)\sim (\alpha M/\eta)t$, 
consistent with the observed scaling $R\sim t^{1/3}$ when the initial radius $R(0)$ is negligible.
This scaling argument relies on assumptions about surfactant redistribution, surface-tension gradients, and flow geometry, which have not been directly verified in the present experiments.

Moreover, a previous theoretical study~\cite{spreading} reported a similar spreading law for surfactant-driven flows in the Stokes regime, 
although the predicted exponent depends on the liquid-layer geometry. 
Because the interfacial surfactant distribution and the underlying flow field were not measured in the present sumi-wari experiments, 
we restrict the comparison to the observed scaling behavior. 
Future measurements of the subphase flow field and the thickness of the sumi layer on the subphase surface during circular-pattern expansion in sumi-wari would allow a more detailed comparison with theoretical predictions for interfacial-tension-driven transport.

Next, we discuss the dynamics observed under low-$c$ or high-$T$ conditions, where a star-shaped pattern appears. 
In this regime, the crack-tip profile approximately follows $y \propto \sqrt{x}$, consistent with the prediction of linear elastic fracture mechanics \cite{lawn}. 
This agreement suggests that elastic fracture plays a dominant role under these conditions. 
As $c$ increases or $T$ decreases, however, the crack-tip profile gradually deviates from this scaling and is better described by $y \propto \sqrt{x-\delta}$, as shown in Figs.~\ref{fgr:plastic} and \ref{fgr:cracktip_aging}. 
Here, $\delta$ characterizes the deviation from the classical crack-tip profile. 
While $\delta \simeq 0$ at $c=0$ and sufficiently large $T$, it increases with increasing $c$ and decreasing $T$. Such a deviation may be associated with deformation processes near the crack tip that are not fully captured by linear elastic theory. 
For example, the Barenblatt cohesive zone model \cite{Barenblatt} provides a possible framework for describing the effects of nonlinear deformation near the crack tip. 
Similar nonlinear deformation mechanisms have also been discussed in the context of soft materials \cite{morishita}.

Various physical mechanisms can be considered for the deviation from 
the classical shape of a brittle crack tip.
Another possible mechanism is the viscoelastic effect. We show a few numerical results of a simple lattice model in Appendix B 
in which similar deviation from the classical crack-tip profile appears owing to the viscoelastic effect. 
However, the model is only a qualitative one and does not explain experimental observations quantitatively partly because the model parameters are not directly related to experimental control parameters.

Overall, our experimental results suggest a crossover from fracture-dominated behavior toward flow-driven transport as $c$ increases or $T$ decreases. 
This crossover may be related to changes 
in the aggregation structure of the sumi colloids or the polymer binder,
which could affect the mechanical response of the film. 
However, the microscopic origin of the observed behavior remains unclear. 
Further investigations, including direct observations of the colloidal aggregation structure and independent measurements of the mechanical properties of the sumi film, are necessary to clarify the underlying mechanisms and distinguish among the possible contributions.

\FloatBarrier
\section{Conclusions}
In this study, we systematically investigated the morphology and dynamics of the sumi-wari phenomenon over a wide range of glycerol concentrations, $c$, and setting times, $T$.
We identified a morphological crossover from star-shaped crack patterns to smooth, circular patterns. 
Quantitative analysis of the crack-tip geometries revealed that, at low $c$ or long $T$, the crack profiles follow the 
classical
linear-elastic scaling $y \propto \sqrt{x}$. 
However, the profiles deviate from this scaling as $c$ increases or $T$ decreases.
In the high-$c$ or short-$T$ regime, the radius of the circular patterns grows according to the scaling law $R \sim t^{1/3}$. 
Both the circular morphology and the growth law closely resemble those observed in sumi-nagashi, suggesting that flow-driven transport of sumi colloids along the subphase surface plays an important role in pattern formation.
These findings suggest a crossover in sumi-wari dynamics from an elastic fracture regime to a flow-driven transport regime as $c$ increases or $T$ decreases. 
This crossover may reflect changes in the physical state of the sumi film.
Future studies could investigate the interfacial viscoelastic properties of the sumi film using a Langmuir trough equipped for interfacial rheology. 
Atomic force microscopy could also provide insights into the microscopic structure of the film. 
Such investigations may help clarify the physical mechanisms underlying the observed crossover from fracture to flow.

\section*{Author contributions}
Author contributions are defined according to the CRediT (Contributor Roles Taxonomy).
Conceptualization: M. Shimokawa;
formal analysis: M. Shimokawa, A. Kinoshita, L. Goehring, L. Pauchard;
funding acquisition: M. Shimokawa, A. Kinoshita;
experimental investigation: M. Shimokawa, A. Kinoshita, L. Goehring, L. Pauchard;
theoretical investigation: H. Sakaguchi;
methodology: M. Shimokawa, L. Goehring, L. Pauchard, H. Sakaguchi;
project administration: M. Shimokawa;
validation: M. Shimokawa, A. Kinoshita, L. Goehring, L. Pauchard, H. Sakaguchi;
visualization: M. Shimokawa, A. Kinoshita, L. Goehring, L. Pauchard, H. Sakaguchi;
writing original draft: M. Shimokawa, H. Sakaguchi;
writing review and editing: M. Shimokawa, L. Goehring, L. Pauchard, H. Sakaguchi;

\section*{Conflicts of interest}

There are no conflicts to declare.

\section*{Data availability}

Data and codes are available upon request to the authors.

\appendix
\renewcommand{\thesection}{Appendix \Alph{section}.}

\FloatBarrier
\section{Sumi-nagashi}
\begin{figure*}[t]
\centering
\includegraphics[width=\linewidth]{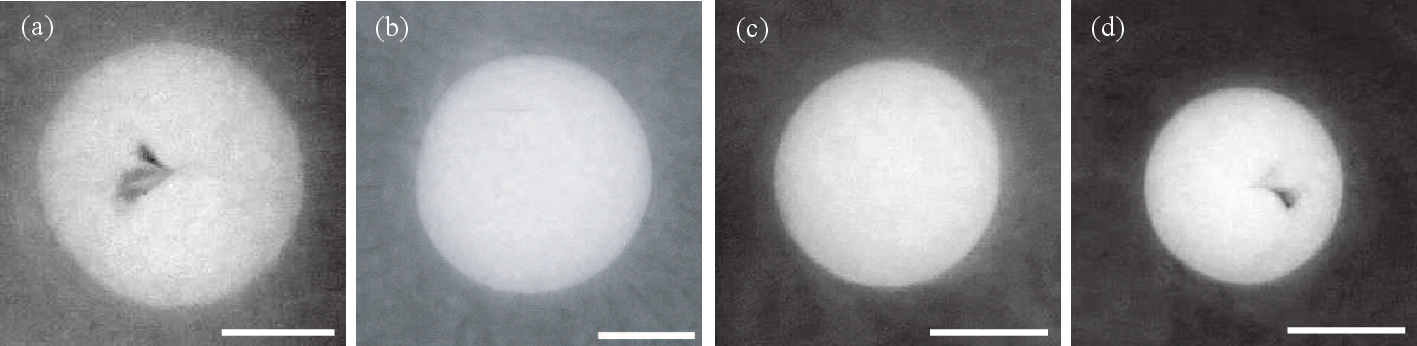}
\caption{Sumi-nagashi patterns observed at glycerol concentrations of (a) $c=0\%$, (b) $40\%$, (c) $60\%$, and (d) $80\%$. The scale bars represent 20 mm.}
\label{fgr:sumi-nagashi}
\end{figure*}
\begin{figure*}[t]
\centering
\includegraphics[width=\linewidth]{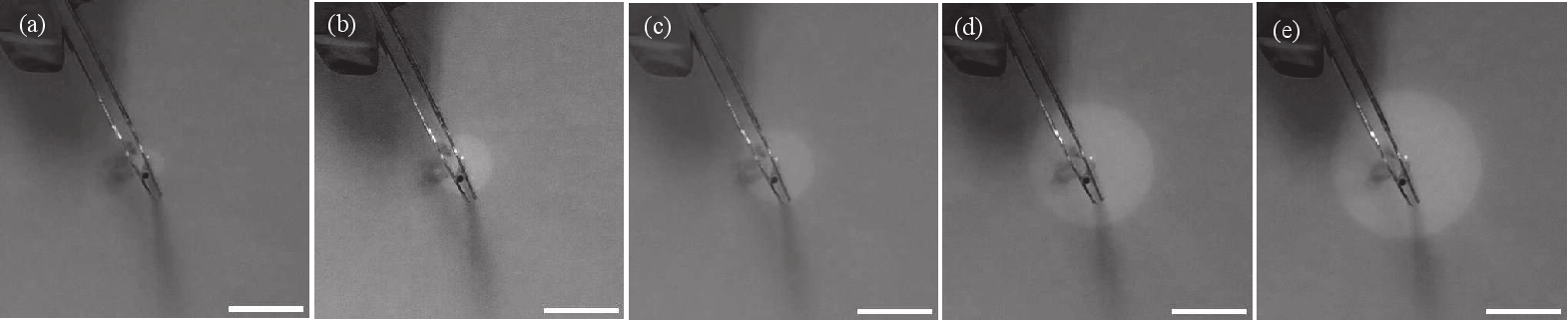}
\caption{Time evolution of a sumi-nagashi pattern in tap water ($c=0\%$). Images were captured at (a) $t=0.1$ s, (b) $0.5$ s, (c) $1.0$ s, (d) $5.0$ s, and (e) $10.0$ s, where $t=0$ corresponds to the moment the surfactant-coated toothpick was inserted into the sumi ink-covered surface. The scale bars represent 20 mm.}
\label{fgr:time-suminagashi}
\end{figure*}

The sumi-nagashi experiments were conducted as follows. First, 150 mL of a glycerol solution was poured into a tray. In contrast to the sumi-wari experiments, the subphase contained no alum. A brush dipped in sumi ink was then gently brought into contact with the surface of the subphase, allowing the ink to spread rapidly. Subsequently, the tip of a toothpick coated with the Triton solution was inserted in the surface using tweezers, as shown in Fig.~\ref{fgr:setup}. This triggered the spontaneous formation of a sumi-nagashi pattern.
Because the subphase contained no alum, no cohesive sumi film formed. Thus, sumi-nagashi can be regarded as the transport of sumi colloids driven by interfacial-tension gradients.

Figures~\ref{fgr:sumi-nagashi}(a)–(d) show the sumi-nagashi patterns obtained at different glycerol concentrations. The patterns remain circular shapes independent of $c$, whereas their radius decreases with increasing $c$. No star-shaped patterns, such as those observed in the sumi-wari experiments, were observed. Similar circular patterns are also found in the high-$c$ or short-$T$ regime of the sumi-wari experiments, as discussed in Sec.~3.

We also investigated the temporal evolution of the sumi-nagashi pattern in tap water ($c=0\%$). 
Figures~\ref{fgr:time-suminagashi}(a)–(e) show the patterns at different times, corresponding to those in the sumi-wari experiments shown in Fig.~\ref{fgr:time-sumiwari}. 
During its expansion, the pattern maintains a circular shape without spikes.

\begin{figure}[h]
\centering
\includegraphics[width=0.4\textwidth]{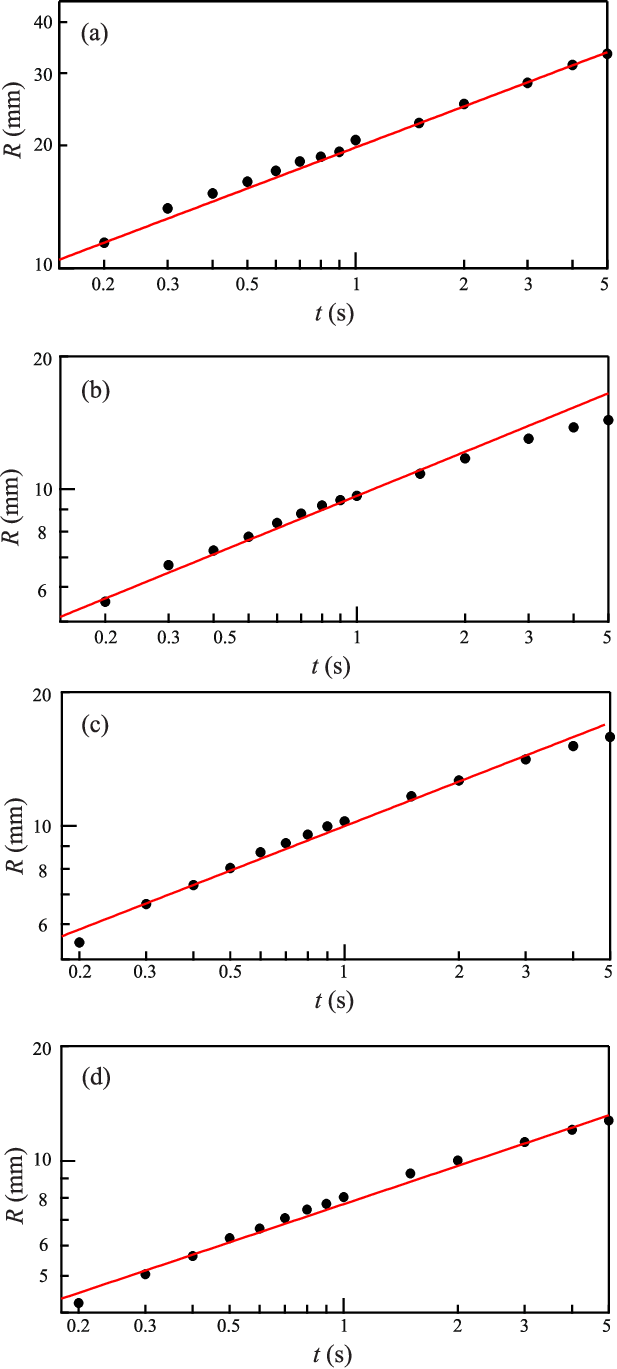}
\caption{Time evolution of the characteristic radius $R$ of sumi-nagashi patterns at glycerol concentrations of (a) $c=0\%$, (b) $40\%$, (c) $60\%$, and (d) $80\%$. 
The time origin $t=0$ corresponds to the moment the surfactant-coated toothpick was brought into contact with the ink-covered surface. The characteristic radius is defined as $R=(r_\mathrm{in}+r_\mathrm{out})/2$, as illustrated in Fig.~\ref{fgr:2A}(a). Solid lines represent power-law fits with an exponent of $1/3$.}
\label{fgr:power-suminagashi}
\end{figure}

Figures~\ref{fgr:power-suminagashi}(a)–(d) show the time evolution of the characteristic length $R$ of the sumi-nagashi patterns at different glycerol concentrations. 
Because the patterns remain circular regardless of $c$, as shown in Figs.~\ref{fgr:sumi-nagashi} and \ref{fgr:time-suminagashi}, we have $r_\mathrm{in}\approx r_\mathrm{out}$. 
Thus, $R$ represents the radius of the circular pattern.

As shown in Fig.~\ref{fgr:power-suminagashi}, $R$ increases with time and follows the scaling relation $R\sim t^{1/3}$ for all glycerol concentrations examined. 
The solid lines represent power-law fits with an exponent of $1/3$, indicating that the growth exponent is independent of $c$. 
Similar scaling behavior is observed in the high-$c$ or short-$T$ regime of the sumi-wari experiments.

\begin{figure}[t]
\begin{center}
\includegraphics[width = 0.9 \linewidth]{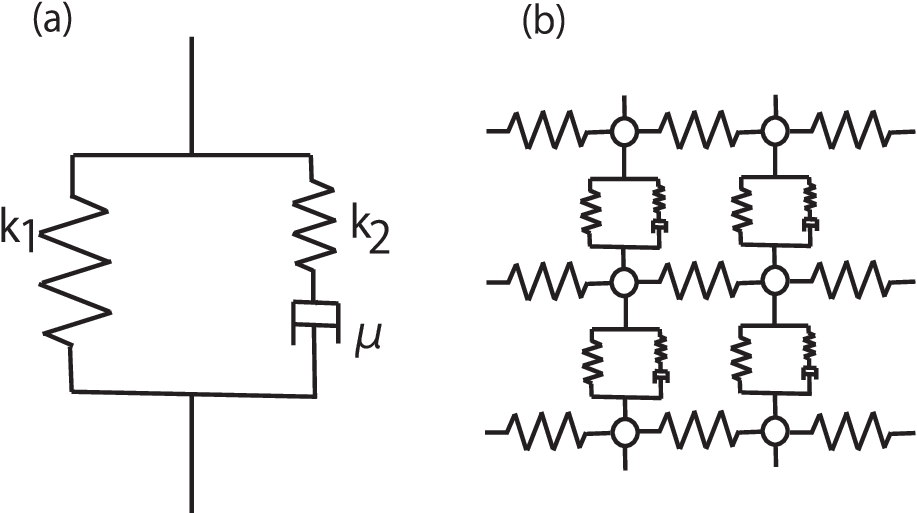}
\end{center}
\caption{(a) Zener model. (b) Square lattice network. }
\label{fig21}
\end{figure}

\begin{figure}[t]
\begin{center}
\includegraphics[width = \linewidth]{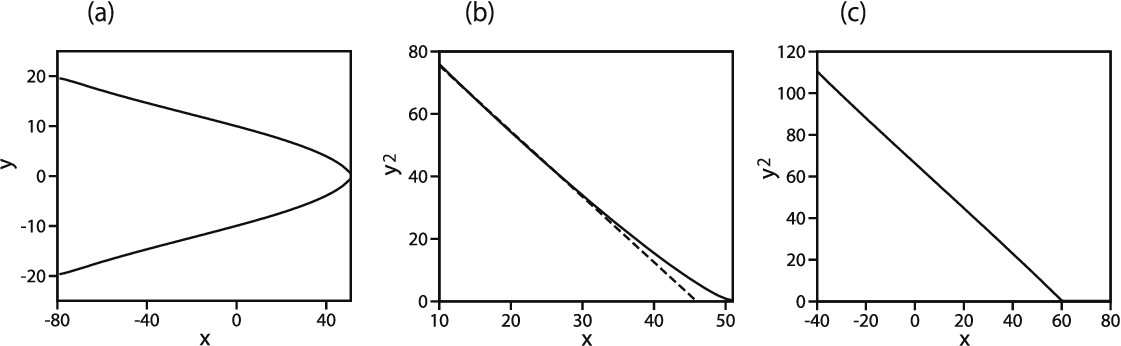}
\end{center}
\caption{(a) Shape of crack surfaces $(x, y)$ at $t=20000$ for $F_0=5$, $k_2=1$ and $k_1=0.025$. 
(b) $(x, y^2)$ plots of (a). 
The dashed line denotes the linear fitting. 
(c) $(x, y^2)$ plots at $t=5500$ for $F_0=5$, $k_2=0$ and $k_1=0.025$.}
\label{fig22}
\end{figure}

\FloatBarrier
\section{Numerical simulation of a phenomenological model}
We propose a square lattice model for crack propagation in a viscoelastic film. 
The initial particle position  ${\bf r}_{i,j}=(x_{i,j},y_{i,j})$ of the $(i,j)$ sites is set to be $(i-(M+1)/2,j-(N+1)/2)$ where $i=1,2,\cdots,M $ and $j=1,2,\cdots,N$. 
The numerical simulation was performed for $N=100$ and $M=160$.   
To simplify the calculation, we considered the motion only in the $y$-direction; that is, $x_{i,j}$ is constant in time. 
The particle on the $(i,j)$ site interacts with the nearest neighbors in the $x$-direction with a spring with spring constant $k_1$, 
and the natural length of the spring is 1, and the spring in the $x$-direction is not broken. 
The particle on the $(i,j)$ site interacts with the nearest neighbors in the $y$-direction via a viscoelastic model called Zener model
\cite{sakumichi} 
shown in Fig.~\ref{fig21}(a). 
A spring of strength $k_1$ and the Maxwell model composed of a spring of strength $k_2$ and a dashpot of viscosity $\mu$ are set in parallel. 
Figure \ref{fig21}(b) shows the network connected with the springs and Zener models.

The equation of motion of $y_{i,j}$ is assumed to be
\begin{eqnarray}
&&\frac{d^2y_{i,j}}{dt^2}=k_1(|{\bf r}_{i+1,j}-{\bf r}_{i,j}|-1)\frac{y_{i+1,j}-y_{i,j}}{|{\bf r}_{i+1,j}-{\bf r}_{i,j}|}\nonumber\\
&&+k_1(|{\bf r}_{i-1,j}-{\bf r}_{i,j}|-1)\frac{y_{i-1,j}-y_{i,j}}{|{\bf r}_{i-1,j}-{\bf r}_{i,j}|}\nonumber\\
&&+k_1(y_{i,j+1}-y_{i,j}-1)+k_2(y_{i,j+1}-z_{i,j}-1)\nonumber\\
&&+k_1(y_{i,j-1}-y_{i,j}+1)\nonumber\\
& &+k_2(z_{i,j-1}-y_{i,j}+1)-\nu\frac{dy_{i,j}}{dt},\label{ep1}\\
&&\mu\left (\frac{dz_{i,j}}{dt}-\frac{dy_{i,j}}{dt}\right )=k_2(y_{i,j+1}-z_{i,j}-1),  \label{ep2}
\end{eqnarray}
where $z_{i,j}$ is a position in the $y$-direction between the spring and dashpot in the Maxwell model, 
and Eq.~(\ref{ep2}) expresses the equality of the viscous and spring forces in the Maxwell model. 
$\nu$ corresponds to the viscosity of the subphase fluid around the particles, 
and $\mu$ denotes the viscosity coefficient of the dashpot.
$\nu=0.5$ and $\mu=1$ are assumed in the following numerical simulation. 
The spring of strength $k_1$ is cut if the length $y_{i,j+1}-y_{i,j}$ is larger than the threshold, 1+$D$, where $D$ is set to 0.1. 
Furthermore, the surface force $F$ by the surface tension difference is assumed to work in the perpendicular direction to the surface at the sites where the spring is cut, 
although the surface force is not expressed in Eq.~(\ref{ep1}). 
Actually, only the $y$ component of the surface tension force works in the $y$-direction. 
Initially, the left spring of the Zener model is cut for $i=1,2,\cdots,5$ between $j=N/2-1$ and $N/2+1$, that is, a short crack is set at the middle of the left edge. 
Free boundary conditions are imposed at the four outer boundaries.  
We further assume that the surface tension force decreases with the crack area $S$ as $F=F_0/S$.  
The surface area is calculated as $S=\sum_{i=1}^{i_t} 2y_{i,N/2+1}$ where $i_t$ is the site number $i$ of the crack tip. 
The crack velocity decreases with $t$ because the surface tension force decreases with the crack propagation. 

Figure \ref{fig22}(a)  shows the crack surfaces $(x_{i,j},y_{i,j})$ of $j=N/2+1$ and $j=N/2-1$ at $t=20000$ for $F_0=5$, $k_2=1$ and $k_1=0.025$. 
The crack tip $i_t$ is 51 at $t=20000$.  
Figure \ref{fig22}(b) shows plots of $(x_{i,j},y_{i,j}^2)$ at $j=N/2+1$ (solid line) and the linear fitting   $y^2=96.5-2.1x$ in the range of $[10,30]$. 
The crack profile deviates from the classical parabolic crack-tip profile, and $\delta$ is estimated to be 5.05.
Figure \ref{fig22}(c) shows a plot of $(x_{i,j},y_{i,j}^2)$ of $j=N/2+1$ at $t=5500$ for $k_2=0$ and $k_1=0.025$. 
The almost straight line suggests that the crack surface is approximately a parabola if $k_2=0$ or the viscoelasticity does not work.

\section*{Acknowledgements}

This work was supported by Yamada Science Foundation, JSPS KAKENHI 24K06978, Sumitomo Foundation Basic Science Research Projects, the JSPS Core-to-Core Program 
“Advanced core-to-core network for the physics of self-organizing active matter (JPJSCCA20230002)”, 
Sasakawa Scientific Research Grant, the Organization for the Promotion of Gender Equality at Nara Women's University. 
M. S. and A. K. thank Prof. Matsuoka at Nara Women's University for supporting experiments. 
M. S. also thanks Prof. A. Davaille at FAST, Prof. H. Kitahata at Chiba University, Prof. A. Vagias at ILL for fruitful discussions.
The authors used ChatGPT (OpenAI) to assist with English language editing and proofreading of the manuscript. 
The authors reviewed and approved all revisions and take full responsibility for the content of the manuscript.



\balance


\bibliography{ref} 
\bibliographystyle{rsc} 

\end{document}